# Synchrophasor Data-Driven Investigation of Real-World Unstable Controller Dynamics

| | | | | | |
| --- | --- | --- | --- | --- | --- |
| **Chetan MISHRA** | **Bikal PUDASAINI** | **Luigi VANFRETTI** | **Jaime DELAREE JR.** | **Kevin JONES** | **Mark MCVEY** |
| **Dominion Energy** | **Dominion Energy** | **RPI** | **Dominion Energy** | **Dominion Energy** | **Dominion Energy** |
| **USA** | **USA** | **USA** | **USA** | **USA** | **USA** |
| **chetan.mishra@dominionenergy.com** | **bikal.pudasaini@dominionenergy.com** | **vanfrl@rpi.edu** | **j.de.l.ree@dominionenergy.com** | **kevin.d.jones@dominionenergy.com** | **mark.mcvey@dominionenergy.com** |

## SUMMARY

Rapid grid decarbonization and the deployment of Inverter-Based Resources (IBRs) have given rise to unforeseen and unwanted dynamics that conventional simulation fails to predict due to a lack of adequate asset models. This work applies measurement-driven analysis techniques, spectral analysis and system identification, to synchrophasor data to diagnose root causes of unforeseen dynamic behaviour across three specific cases. *Case 1: Data Center UPS Instability (14.7 Hz).* Following the decommissioning of a hydro power plant, a region experienced sustained oscillations. Long-term data analysis revealed a latent 10–11 Hz mode with reduced damping margin, which could result in a 14.7 Hz saturated plant response. The root cause was traced to the input stage of UPS units and verified by the data centre operator. *Case 2: PV Controller Delay (0.05 Hz).* A PV plant exhibited slow, square-wave-like reactive power response following a line outage. System identification ruled out conventional nonlinearities, instead pinpointing significant feedback delays within the plant controller. *Case 3: Abnormal PV plant dynamic behaviour during sunrise and sunset (0.07 Hz).* A 105 MW PV facility showed recurring abnormal dynamic response during sunrise and sunset (low active power operation). Analysis identified the cause as nonlinear inverter dynamics attempting to maintain power factor during ultra-low output periods (<1 MW), combined with disabled POI voltage control and low measurement accuracy. Overall, this paper illustrates synchrophasor measurement-based spectral analysis and system identification serve as a vital diagnosis tool to understand emerging dynamics from inverter-based assets, especially where models are absent. By isolating specific root causes - hardware design, control delays, and nonlinear logic, the methodology enables targeted mitigation strategies for grid stability.

# 1 Introduction

The aggressive global transition toward decarbonization across the world has resulted in unprecedented challenges for power system integration of inverter-based resources (IBRs), such as solar photovoltaics (PV), wind energy, and battery energy storage systems (BESS). Unlike traditional synchronous generators, which provide inherent physical inertia and predictable fault responses, IBRs rely on fast-acting power electronic interfaces and complex control algorithms. While these technologies offer high flexibility, their proliferation has introduced a new class of stability challenges—collectively known as IBR instability phenomena ranging from sub-synchronous oscillations to rapid control-grid interactions [1] [2]. A large body of research is dedicated to advancing the understanding of mechanisms behind IBR-driven instability. Some of the possible causes are unstable inverter dynamics during weak grid conditions [3] and time delays in control loops [4]. Simultaneously, the power industry has increasingly leaned on Electromagnetic Transient (EMT) and phasor-domain simulations to investigate real-world stability events. In the ERCOT system, these models have been instrumental in diagnosing oscillatory behavior within renewable-integrated corridors, identifying control-network interactions, and evaluating mitigation strategies such as control-loop tuning and operational curtailments [5]. Similarly, the Australian Energy Market Operator (AEMO) has employed high-fidelity model-based analysis to reconstruct disturbance events, specifically focusing on the intersection of weak-grid conditions and inverter control dynamics [6]. To complement these time-domain studies, frequency-domain techniques, specifically impedance-based stability analysis, have emerged as a critical tool for identifying resonance conditions and control interactions without requiring full disclosure of internal 'black-box' parameters [7].

Although these studies have significantly advanced technical understanding, a persistent gap remains between simulation results and utility decision-making. In many cases, the prevailing approach assumes that sufficiently detailed models can serve as the primary basis for operational or planning decisions, yet actual field experience often reveals missing dynamics [8] in real-world models, control modes not reflecting actual conditions [9], and in some cases, even lack of models [10]. Moreover, utilities need to be cautious, and avoid using simulation as a substitute for real system understanding rather than as a tool that supports it, and this approach has often proved inadequate for complex IBR-driven stability problems. The limitation is especially important for IBR stability studies, where current practice tends to emphasize model development and scenario analysis more than measurement-based validation and observed dynamics. As a result, many studies are informative but not always actionable when field behavior departs from model assumptions. A viable alternative to simulation-based analysis is the exploitation of measurement data to understand emergent IBR-driven stability problems, which becomes critical when models are not available.

The deployment of phasor measurement units (PMUs) has significantly improved the power system industry’s ability to observe dynamics. Over the last two decades, this capability has driven the development of a large body of measurement-based tools for wide area monitoring [11] [12], oscillation detection [13], [14] and localization [15]. However, much of this progress has been centered on online monitoring applications for known classes of behavior. In practice, to be most effective, most synchrophasor tools require a prior understanding of the dynamic phenomena being tracked, for example, a particular wide area mode has a frequency within a narrow bandwidth (e.g., ~0.2 Hz) and is always observable from the system’s ambient response. Beyond wide area dynamics, a substantial amount of problematic behaviors emerge first as localized, intermittent, weakly understood, or operationally ambiguous signatures, that often not conform to existing assumptions [16]. In such cases, a tool optimized for detection of a predefined class of behavior can be misleading: it may neglect the phenomenon entirely, classify it incorrectly, or direct attention toward the wrong physical interpretation. Moreover, to date, the industry’s use of measurements is limited to real-time control room applications, entirely focusing on issues requiring immediate attention and or well-known wide area issues, while largely overlooking subtle clues in data such as undesirable control interactions [17], that have a potential to lead to severe events. Therefore, to move beyond reactive monitoring, there is an urgent need to complement real-time synchrophasor applications with engineering analytics based-on data driven methods that can focus on increasing our understanding of the system behavior and exploratory analysis. Such analytics can help identify emerging or previously unrecognized dynamic behavior, distinguish physical phenomena from data-quality artifacts [18], and better inform how operators and engineers reason about system behavior beyond predefined event categories.

A major challenge in analysing ambient or 'non-event' data is that measurements no longer reflect the free response of a deterministic system, i.e., the system behaviour is not directly obvious from the signal itself. Instead, they represent a system driven by persistent, low magnitude, unknown random perturbations. Consequently, the underlying system properties are embedded within the statistical characteristics of a random process, where the observed signal is merely a single realization of that process. Gaining physical insight from such data therefore requires statistical inference [19], and a wide range of parametric approaches exist for estimating underlying system modes from ambient data [20] [21] [22]. These fit time-series models of linear systems to measurement data, with parameters capturing statistical properties and dynamic information. Such methods excel for wide-area electromechanical modes, where underlying assumptions align well, but they may not be suitable to analyse real world controller behaviours. On the other hand, non-parametric approaches, such as frequency-domain (spectral) analysis [23], impose minimal assumptions when modelling and flexibly capture diverse phenomena, deferring interpretation (by imposing additional assumptions) to the analyst and therefore perfect for engineering analysis type applications. Given the oscillatory nature of power system dynamics of interest, spectral methods effectively reveal, isolate, and characterize real-world local dynamics, as demonstrated in this paper.

To the best of our knowledge, Dominion Energy is at the forefront of measurement-based data-driven engineering analysis using ambient synchrophasor data. The present work serves as a guideline for analysts approaching purely measurement-based studies of real-world assets, providing insight beyond basic oscillation quantification (i.e., frequency and location). No standard approach exists for diagnosing all potential dynamic issues; however, sufficiently distinct examples can equip analysts to handle a broad class of cases. We demonstrate how by analysing historical measurements reveals recurring spectral patterns and their relationships to system loading, generation dispatch, and grid topology changes, exposing instability mechanisms and mitigation strategies.

# 2 Spectral Analysis Tools for Synchrophasor Data Analysis

This section provides a brief review on the underlying concepts behind the spectral analysis tools used throughout the paper. Ambient data in power systems [20] can approximately be modeled as output(s) $y \in R^m$ of a linear system driven by white noise (completely random) input(s) $u$, where their relationship can be modeled using the impulse response function $h(t)$ of the system as,

$$y(t) = \int h(t - \tau)u(\tau)d\tau \tag{1}$$

where $h(t)$ completely characterizes the system properties in terms of what dynamics (modes) exist, how stable they are and what devices are responsible for each. However, in real world applications, the input $u(t)$ is unknown (fault, random load variations, etc.) and therefore the key challenge is characterize the system properties from output $y$ measurements only. To illustrate these concepts, the output $y$ of a damped oscillator $\Sigma(m = 1, k = 2, d = 0.1)$ is shown in ***Figure 1*** under two types of external force $u$: a random input (to emulate ambient conditions) and a transient (to mimic fault like behavior), which is represented and characterized by:

$$\begin{matrix} \Sigma(m, k, d): m\ddot{y} = u - ky - d\dot{y}, y(0) = \dot{y}(0) = 0 \\ h(t) = \dfrac{e^{\sigma_r t} \sin(2\pi f_r t)}{m 2\pi f_r} \end{matrix} \qquad \lambda_{1,2} = \underbrace{-\frac{d}{2m}}_{\sigma_r} \pm j2\pi \underbrace{\frac{\sqrt{4mk - d^2}}{2m \times 2\pi}}_{f_r} \tag{2}$$

This system has a single complex eigenvalue pair $\lambda_{1,2}$, a mode whose frequency is $f_r = 0.225\ Hz$ and stability is quantified by damping ratio $\zeta_r \in [0,1] = \frac{d}{2\sqrt{mk}} = 0.035$. Note that the transient response is a scaled and shifted version of $h(t)$, and thereby making it easy to estimate natural frequency and damping, unlike ambient response, which resembles noise.

A key frequency domain statistic for jointly analyzing multiple random processes $\{y_1(t) \dots y_m(t)\}$ (e.g. ambient voltage data measured at different nodes in the system) is Cross Spectral Density (CSD) matrix $S(f)$, in which $S_{ij}(f)$ measures how the frequency components, $f$, of the $y_i$ and $y_j$ processes relate to each other in terms of shared power and phase difference. In the present work, CSD, which is central to most tools, and is estimated from measurement data using Welch’s method [23]. The diagonal term of the CSD matrix $S_{ii}(f)$ is called Power Spectral Density (PSD) of $y_i$, which represents the distribution of average (over all realizations) $y_i's$ power over frequency, a key quantity when discerning oscillatory dynamics from noise as done in Section 3.1.1, see ***Figure 5***, and in Section 3.3.2, see ***Figure 22***. For the previous example (2), the PSD estimates of $y(t)$ and $u(t)$ (“noise” data) are shown in ***Figure 2***, where we see $u's$

PSD being practically constant (a characteristic of a purely random process), whereas $y's$ PSDs has a single peak centered at $f_r = 0.225\ Hz$ Hz, the natural frequency of the oscillator.

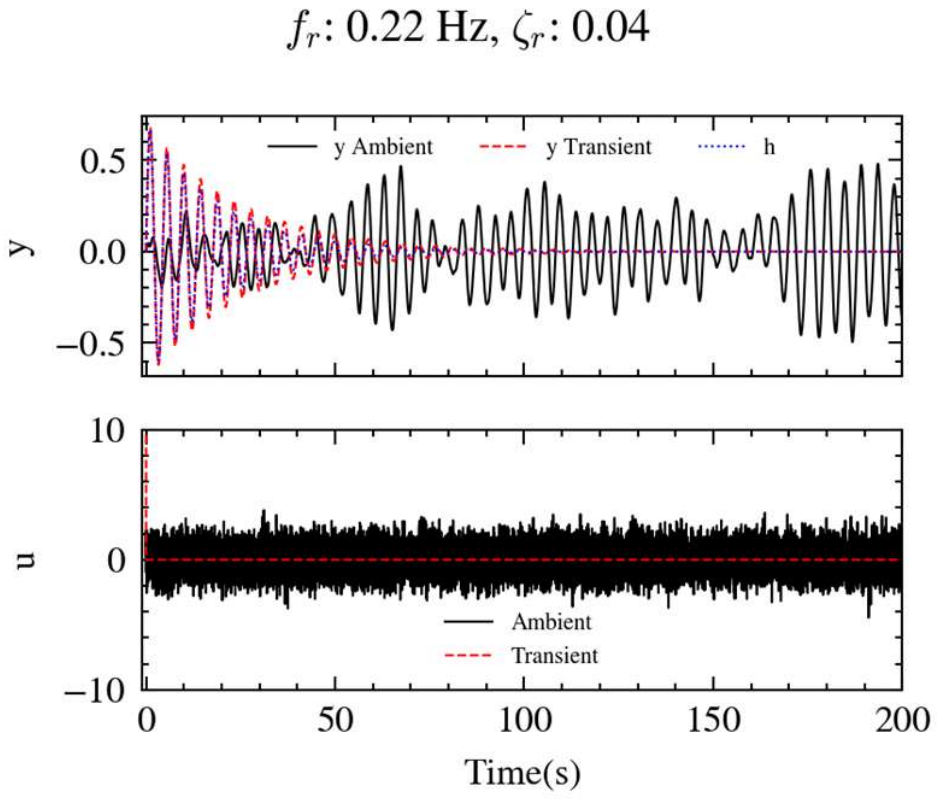

***Figure 1- Response of Damped Oscillator***

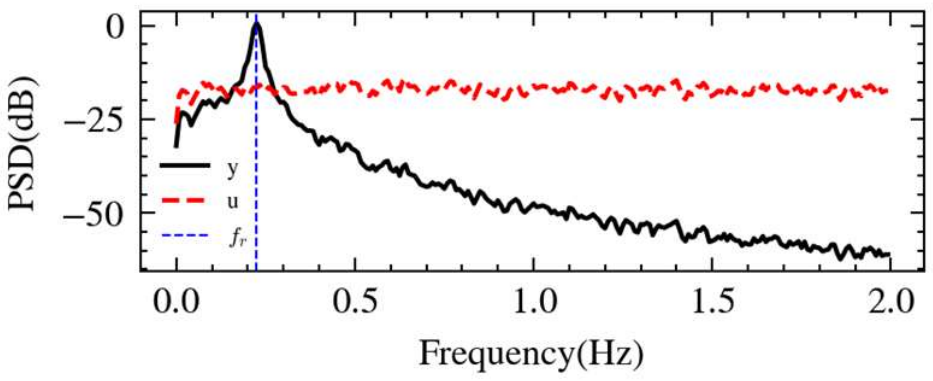

***Figure 2- PSD of Damped Oscillator***

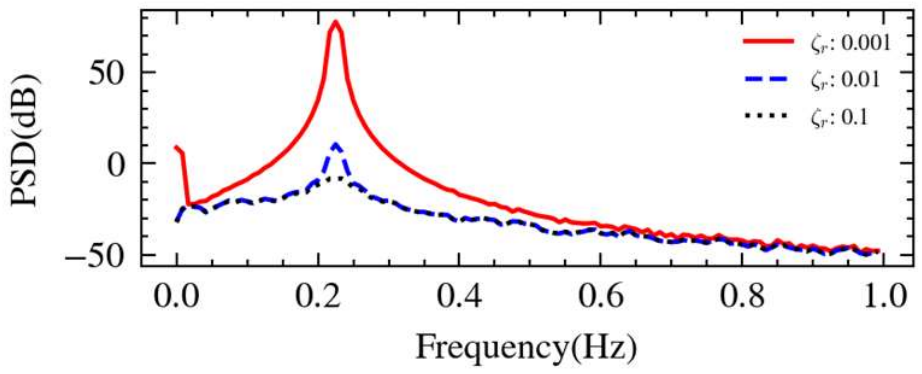

***Figure 3- Effect of Damping Ratio on PSD***

This is because a linear system in the frequency domain acts as a frequency dependent transform that shapes the constant PSD of a purely random input $u$ into a curved PSD through the following relation,

$$S_{yy}(f) = H(f)S_{uu}(f)H^H(f) = H(f)S_{uu}H^H(f) \tag{3}$$

where frequency response function $H(f)$ is basically the frequency domain representation of the impulse response $h(t)$ and therefore encodes all the system properties. For the previous example $H(f) = \frac{1}{ms^2+ds+k}|_{s=j2\pi f}$. While we still cannot estimate it without knowing $u$, $u$ has a much simpler representation as a constant (in the frequency domain). Furthermore, each mode (i.e., the system dynamics) dominates in the neighborhood of its own frequency $f_r$ [24], allowing one to isolate them directly,

$$S_{yy}(f) \approx\propto \frac{1}{\sigma_r^2+\left(2\pi(f-f_r)\right)^2} \times \phi_r\phi_r^H\,, \forall f \in\ N_\delta(f\colon |f - f_r| < \delta) \tag{4}$$

where $N_\delta$ is the neighbourhood $f_r$ and $\delta$ is a positive real number giving the radius of the neighborhood. Meanwhile, $\phi_r$ is its mode shape (a constant vector), which gives insight into relative participation of different components in the observed dynamics/ mode, thereby helping with source localization as carried out in Section 3.1.1, see ***Figure 7*** and ***Figure 8***. The only frequency dependent term is $\frac{1}{\sigma_r^2+(2\pi(f-f_r))^2}$, which is a scalar and more importantly solely a function of the mode’s properties. It has a local maximum at $f = f_r$, which helps discern dynamics (from noise). Furthermore, less stable a mode (smaller $\zeta_r$), larger is $S_{yy}(f)$ with it being more concentrated around $f_r$, as illustrated in ***Figure 3*** for the oscillator example. Observe that this is exploited in RMS energy detectors to determine oscillation events and/or to track stability of known modes [25], which is applied in Section 3.1.3. Note that oscillations can be treated as a special case $\zeta_r \rightarrow 0$. To summarize, this special structure of $S_{yy}(f)$ allows for identification and targeted analysis of dynamics of interest without the need for models and/or even measuring random input perturbations.

In some applications, one may require isolating a specific device’s behavior from the grid to identify potential stability issues or simply to estimate its model (useful in the absence of a detailed vendor model), i.e., estimating the device’s $h(t)$ (in the time-domain) or $H(f)$ (in the frequency-domain). This is unlike the output only analysis we discussed above and requires access to measurements of the input, $u$. In this regard, system identification techniques can be leveraged [26], which are applied in Section 3.2.2, see ***Figure 18***, and Section 3.2.3, see ***Figure 19***, where a non-parametric approach estimates $H(f)$ directly from CSD as

$$\hat{H}(f) = S_{yu}(f) \cdot S_{uu}^{-1}(f) \tag{5}$$

Finally, the tools described above assume that the underlying system stays the same in the analysis window, i.e., the random process (which excites the system) is stationary, which does entirely hold true for real world power grid [16],

$$y(t) = \int h(t,\tau)u(t-\tau)d\tau \leftrightarrow S_{yy}(t,f) = H(t,f)S_{uu}H^{H}(t,f) \tag{6}$$

However, in general, the power grid is slow varying, i.e., $H(t+\tau,f) \approx H(f) \forall \tau \in N_{\gamma}(t: |t-t_w| < \gamma)$, where $t_w$ is the center point of the neighborhood of $t$ and $\gamma$ is a positive real number giving the radius of the neighborhood. Within $N_{\gamma}$ the response in $y(t)$ is quasi stationary, which allows using a sliding window approach [27] to estimating time varying CSD $S_{yy}(t,f)$. Here, the time-dependent counterpart of PSD (diagonal of CSD) is referred to as the spectrogram and is especially helpful when analyzing evolution or identifying precursor to stability issues, as shown in Section 3.1.2, see ***Figure 9***, and in Section 3.3.2, see ***Figure 23***.

# 3 Case Studies on Real World Data Driven Analysis of Controllers

## 3.1 Case 1: 14.7 Hz Data Center Oscillations

The event of interest shown in ***Figure 4*** is a 2 hour long sustained oscillation in voltage magnitude observed in a data center rich region, triggered by taking offline a hydro power plant (see (A) in ***Figure 4***), before arbitrarily vanishing (see (B) in ***Figure 4***). The goal of this work is to understand the underlying mechanism behind this behaviour and to answer the question of whether such an event could have been anticipated, and therefore, prevented.

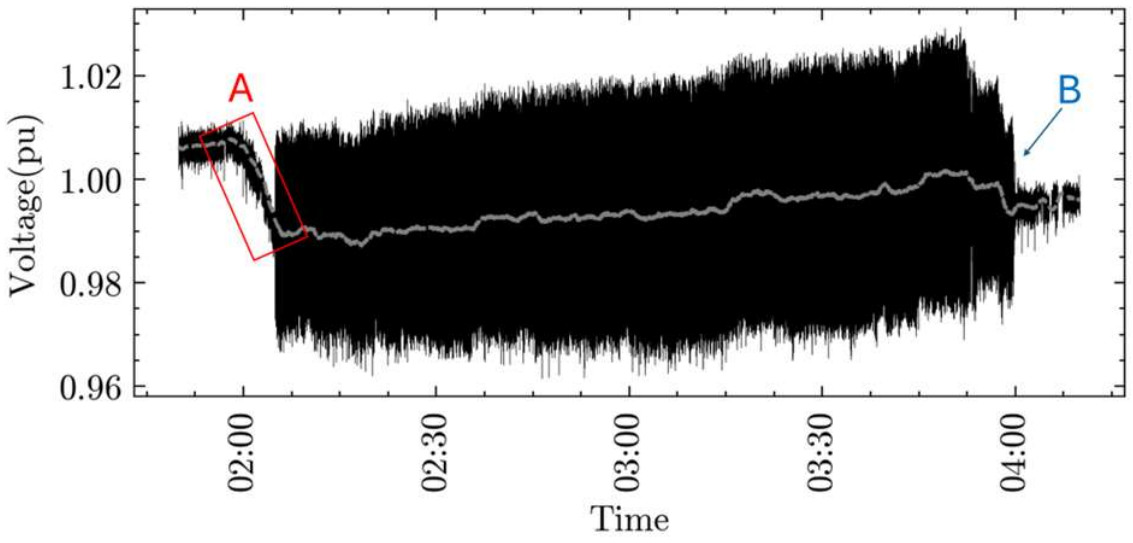

***Figure 4 - Case 1: Oscillation Event***

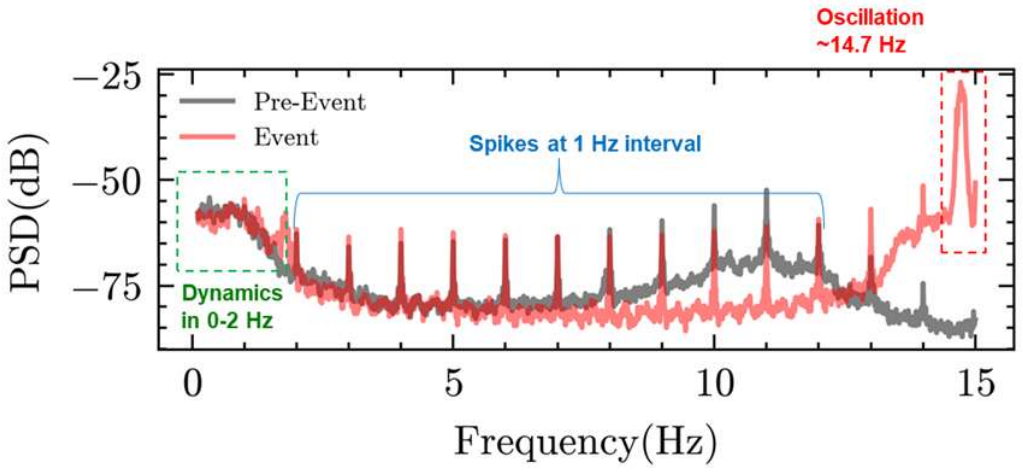

***Figure 5 - Voltage Magnitude Spectra Pre-Event vs During Event***

The analyzed region shown in ***Figure 6*** comprises Dominion Energy's 115 kV network containing three data center substations (D1, D2, D3), two solar photovoltaic installations (C: 50 MW; H: 85 MW), and a 267 MW hydroelectric facility (K). Synchrophasor measurements, recorded at 30 Hz via Digital Fault Recorders (DFRs) with nominal 4800 Hz sampling and 960 Hz filtering, were obtained from five substations with PMU instrumentation (C, D1, D3, H, P).

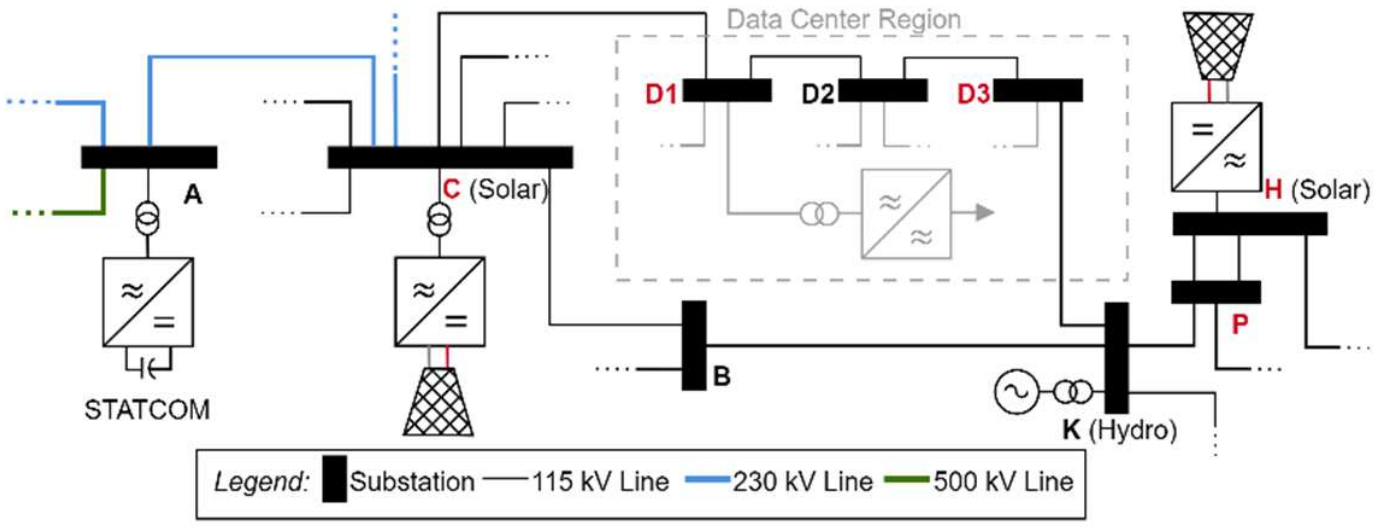

***Figure 6 - Case 1: Study Subsystem***

### 3.1.1 Characterization and Source Localization

Comparing pre and during event voltage magnitude spectrum at data center bus D1 in ***Figure 5*** revealed the following. (1) The emergence of a prominent, narrow-band spectral peak in 14–15 Hz during event; (2) a significant reduction in the 10–12 Hz signal power, and (3) unchanged spectral spikes at integer multiples of 1 Hz. The ~14.7 Hz oscillation is close to Nyquist (15 Hz). Nevertheless, higher-resolution waveform data from a DFR at station D3 corroborated the PMU findings, providing several seconds of high-fidelity data to support the analysis. Estimating the mode shape for 14.7 Hz component in voltage magnitude measurements revealed maximum participation at substations D1 and D3 (the data center locations) as shown in ***Figure 7***, hinting towards the data center buses being the source.

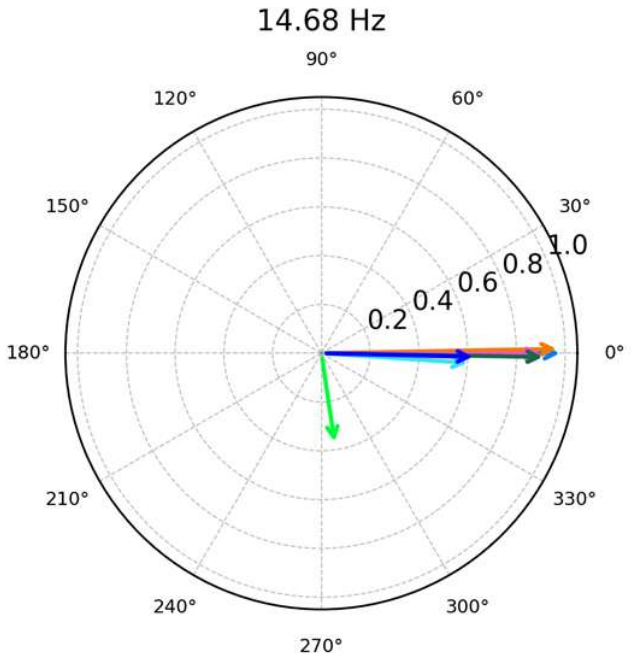

| Channel | Magnitude | Angle |
| --- | --- | --- |
| D3-K | 1.000 | 0.0° |
| D3-D2 | 0.987 | 1.1° |
| D1-C | 0.925 | -0.2° |
| D1-D2 | 0.930 | -1.0° |
| C Solar | 0.389 | -81.6° |
| H-K | 0.623 | -3.8° |
| H Solar | 0.643 | -1.3° |

***Figure 7 - Voltage Magnitude Mode Shape***

| Channel |
| --- |
| Q |
| P |
| Scaled V |

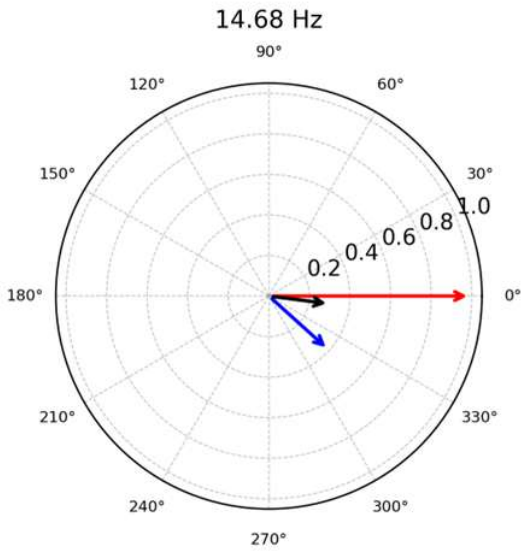

***Figure 8 - Relative Participation of P,Q***

To confirm this, participation of P and Q injections of the data center buses in 14.7 Hz were analyzed together in ***Figure 8*** , which illustrates that the reactive power dominates. In addition, observe that the reactive power and voltage magnitudes (scaled for clarity) oscillating in-phase, which is characteristic of a Volt-VAR coupling rather than MW or synchronization issues.

### 3.1.2 Oscillation Mechanism

To diagnose the main ~14.7 Hz dynamics, we analyzed precursors in the data. Spectrograms of voltage at substation D1 revealed intermittent energy bursts at 10–11 Hz, which ceased at the onset of the main event (***Figure 9***). These "blips" acted as periodic pulse inputs [28], triggering a ring-down response of the local dynamics (***Figure 10***).

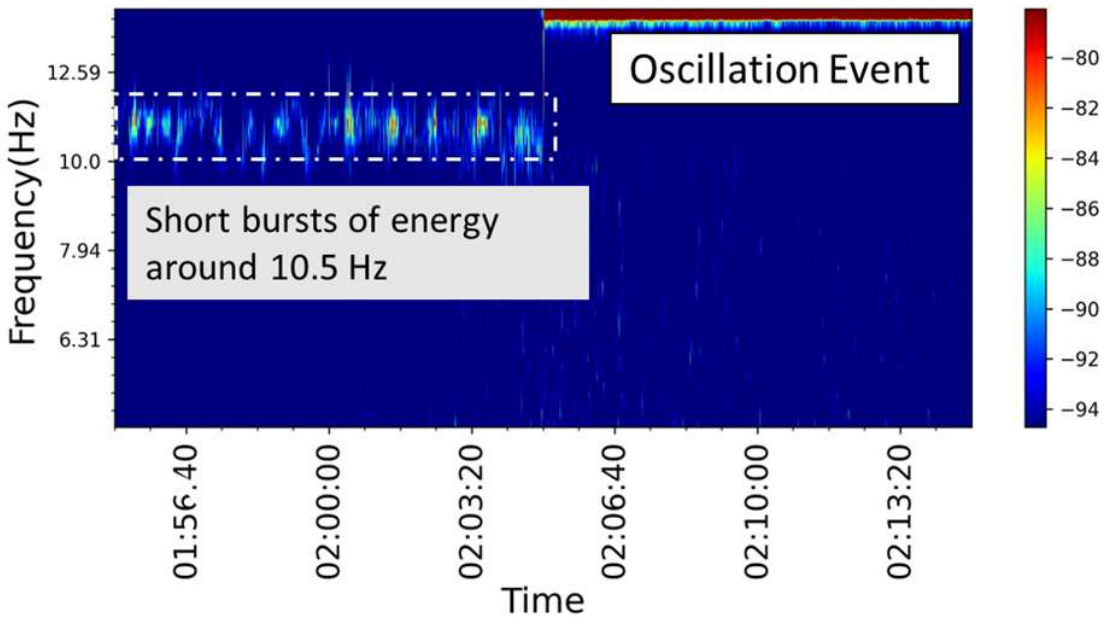

***Figure 9 - ~14.7 Hz oscillation Preceded by Intermittent Power in 10-11 Hz***

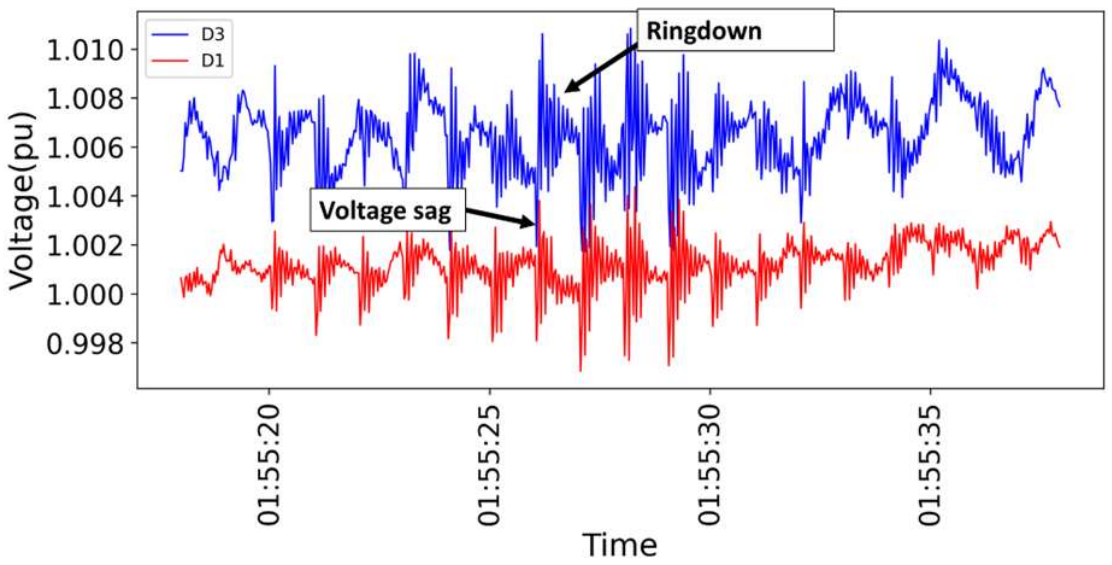

***Figure 10 –Periodic Pulse Input Triggering Ringdown Mode Response***

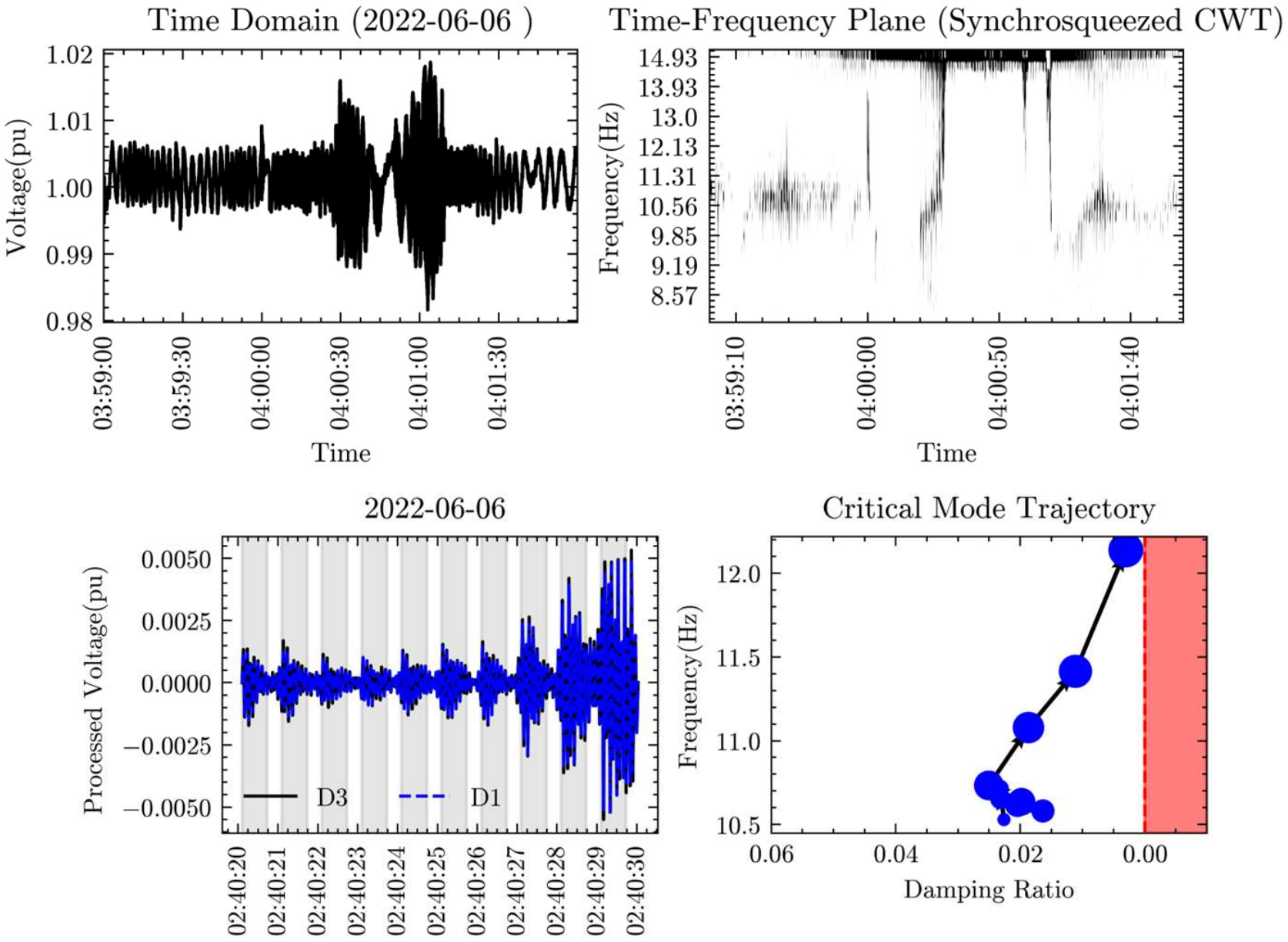

***Figure 11 - Analysis of Critical Mode Behind Oscillation for a Similar Event***

Analysis of seven similar historical events confirmed this pattern, as shown in ***Figure 11***, where it can be observed that in the moments preceding each major oscillation, a critical mode at 10–11 Hz showed progressively decreasing damping. When the mode's damping crossed zero, the system abruptly jumped into a large-amplitude 14.7 Hz oscillation. This behavior indicates the instability mechanism is not a smooth bifurcation but rather the formation of a limit cycle [29]. As the 10-11 Hz mode becomes unstable, its trajectory spirals outward until it is constrained by hardware saturation limits in the power electronic controllers, creating a bounded, high-amplitude periodic orbit at 14.7 Hz.

### 3.1.3 Long Term Trend of 10-11 Hz Critical Mode

In this section, we attempt to address the question of whether or not it is possible to anticipate, and thereby prevent, this particular oscillation. Given that the critical mode is identified in 10-11 Hz, this translates to tracking its stability over time, which we do using the following metric (akin to that used by RMS energy detectors [25]):

**Metric to Track Critical Dynamics:** $\log\left(\frac{\int_{f\in(10,11)} \hat{S}_{yy}(t,f)df}{\int_{f>2} \hat{S}_{yy}(t,f)df}\right)$ (7)

As discussed in Section 2, a decrease in stability results in a higher PSD value, which the numerator of the above metric can capture. For visual insight, $S(t,f)$ for a specific time window $t$ is plotted in ***Figure 5*** (pre-event period), which shows that > 2 Hz, the frequency response function $H(f)$ can be thought to be comprised of the single mode/dynamics of interest in 10-11 Hz, whereas the peaks at 1 Hz, 2 Hz… are not a part of $H(f)$ but rather from the periodic input $u$ (part of $S_{uu}(f)$). The term in the denominator is used for normalizing the metric, i.e., to make the metric robust to change in input noise PSD (by cancelling it with numerator) and/or any other broadband inputs like transients / faults, which allows comparing behaviors across time. A similar metric for > 14 Hz range is also calculated to track the actual oscillation, and is plotted along with that (7) in ***Figure 12*** for a time period of 1 year leading up to the oscillation events in June, one of which was shown in ***Figure 4***. It can be observed in ***Figure 12*** that the > 14 Hz metric (red) stays low for most of the analysis window, only achieving large values when oscillations happen in June 2022. On the other hand, before March 2022, there are 3 separate instances where the metric tracking 10-11 Hz (black), presents large spikes. This coincided with days when an outage took place in the data center region, thereby weakening the grid and making the critical dynamics less stable. This implies that through appropriate means, tracking this metric over time could have served as an early indicator of the emerging issue. Furthermore, an unexplainable phenomenon happens starting March 2022, where one sees a gradual increase in the 10-11 Hz metric, pointing towards degrading stability of the dynamics of interest, as the system operated increasingly close to critical operating conditions – again, tracking the evolution of this metric can offer potential early-warning indicators for preventive intervention.

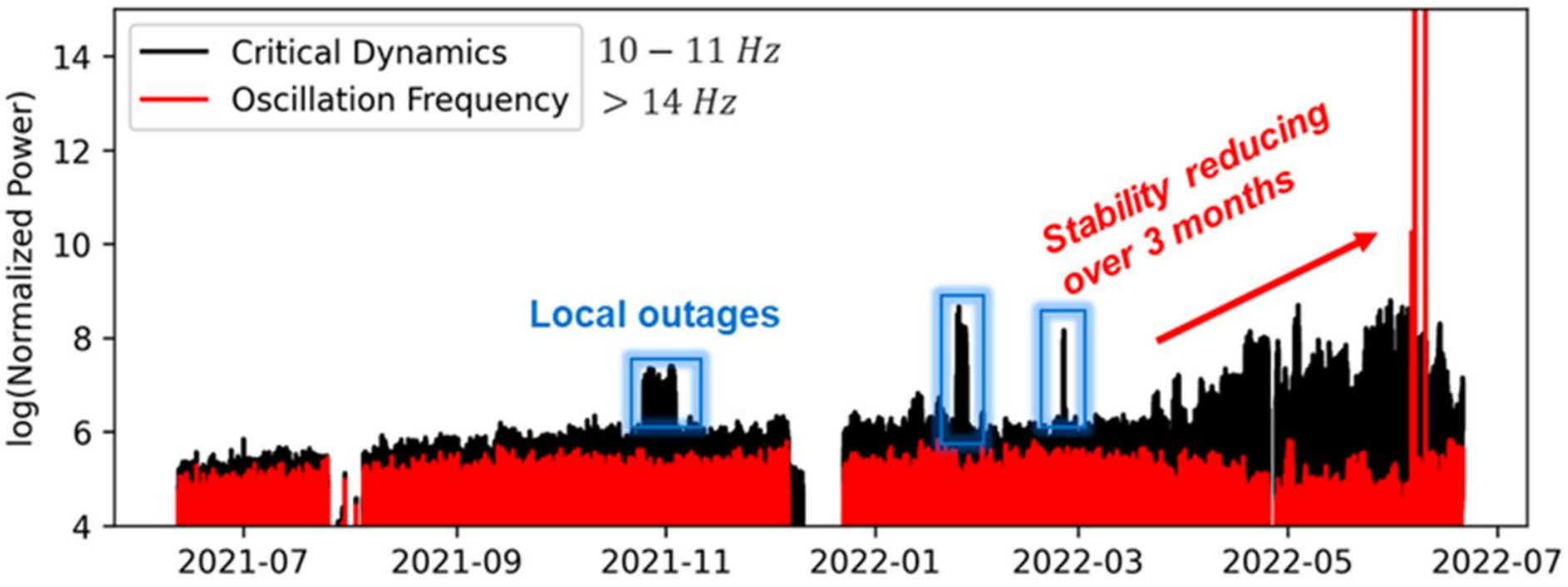

***Figure 12 - Long Term Evolution of Critical Mode Power***

## 3.2 Case 2: Atypical 0.05 Hz Response from a Solar PV Plant

***Figure 14*** shows a one-line diagram during a local line outage (line C-B) near a 75 MW solar PV plant (Substation C), which triggered an unexpected slow, sustained, and square-like response in voltage magnitude, as shown in ***Figure 13***, with approximately ± 0.03 pu deviation from its setpoint. Unlike conventional electromechanical dynamics, this response exhibited non-sinusoidal characteristics and was isolated to the reactive power and voltage responses, while active power remained unaffected. The response vanished immediately upon line restoration, hinting towards a weak grid voltage controller interaction. The goal of this analysis aimed to help explain the square-wave-like oscillation characteristics through time series analysis.

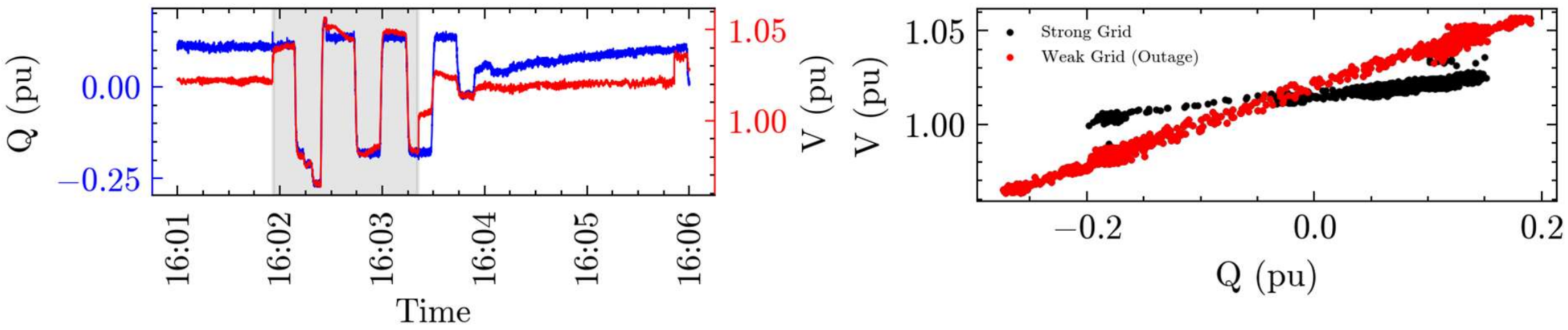

***Figure 13 - Case 2: Atypical PV Plant Volt-VAR Response***

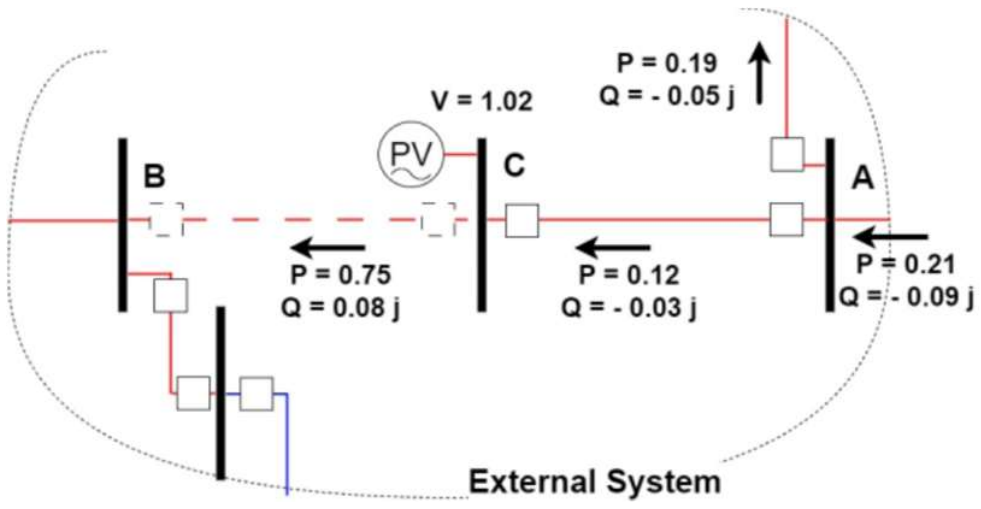

***Figure 14 - Study System***

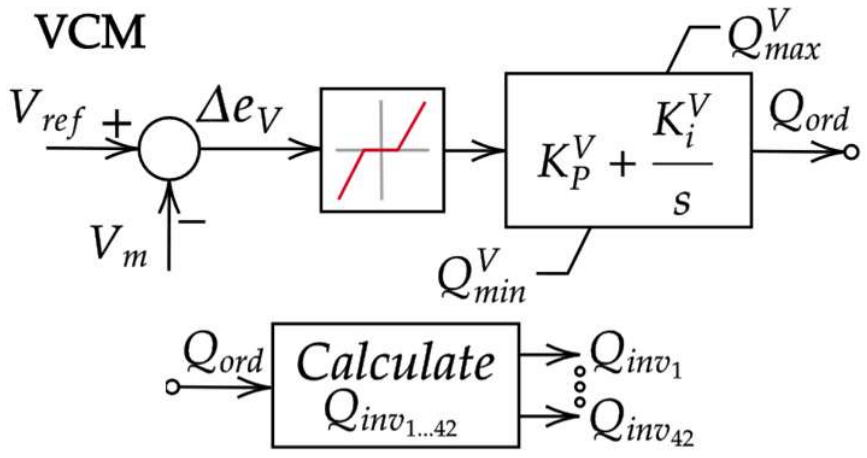

***Figure 15 - PPC Voltage Control Mode Logic***

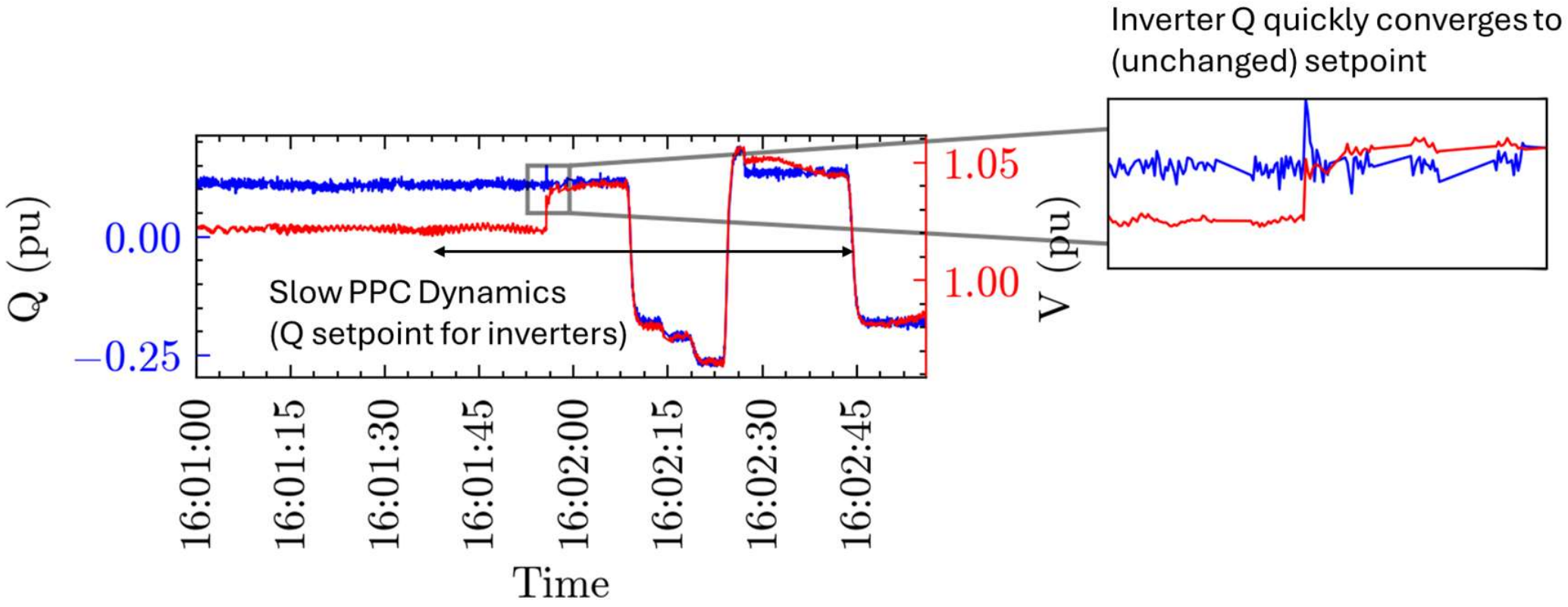

***Figure 16 - Slow PPC + Fast Inverter as a Two-Time Scale System***

### 3.2.1 Plant Control Logic

PV plants employ hierarchical control where the power plant controller (PPC) issues P and Q setpoints (see ***Figure 15***) that inverters track [9]. While inverter dynamics are usually fast and stable, PPC dynamics are significantly slower, enabling a two time-scale analysis. In ***Figure 16***, the reactive power output jumps instantaneously at line outage but quickly returns to the PPC setpoint—demonstrating stable inverter response. The subsequent slow response (nearly square-like) originates from PPC dynamics, identifying the PPC as the source of under-damped dynamics rather than inverter instability.

### 3.2.2 Explaining the Mechanism Leading to the Square Wave Response

Square wave oscillations in power plant control systems have traditionally been attributed to nonlinear phenomena, particularly controller saturation. However, the plant response in ***Figure 17*** reveals that the square wave behavior appears even in small signal regimes near equilibrium, which necessitates closer investigation of the plant controls. However, since an accurate model is unavailable (this asset falls below the 100 MW threshold for mandatory NERC MOD-032/033 modeling), we leverage system identification to estimate one. The PPC operates in voltage control mode with a linear control structure (see ***Figure 15***) , motivating the input-output model [9]:

$$\underbrace{Q(f)}_{output} = G(f)\underbrace{V(f)}_{input} + \underbrace{\epsilon(f)}_{unexplained} \tag{8}$$

where $Q(f)$ and $V(f)$ represent reactive power output and point-of-interconnection voltage, and $G(f)$ is the controller open loop transfer function to be estimated. Analysis of the phase response $\angle G(f)$ estimate (see ***Figure 18***) reveals a consistent linear component of $2\pi f t_d$ that is characteristic of feedback delay $t_d$ with an estimate of $t_d = 10$ seconds. This can be corroborated by ***Figure 16***, which shows voltage transitions preceding reactive power response by several seconds. This large delay, combined with integrating controller action, destabilizes the Q-V feedback loop under weakened grid conditions.

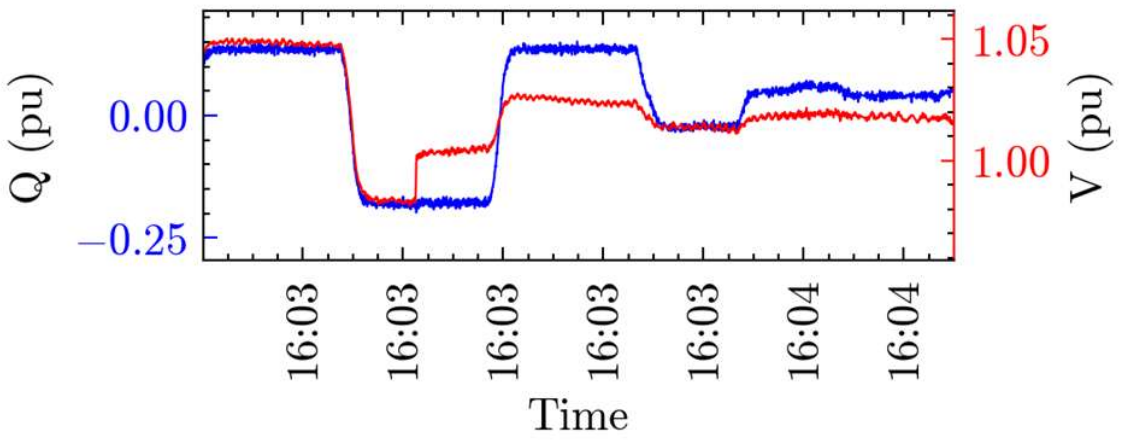

***Figure 17 - Square Wave in Small Signal Response***

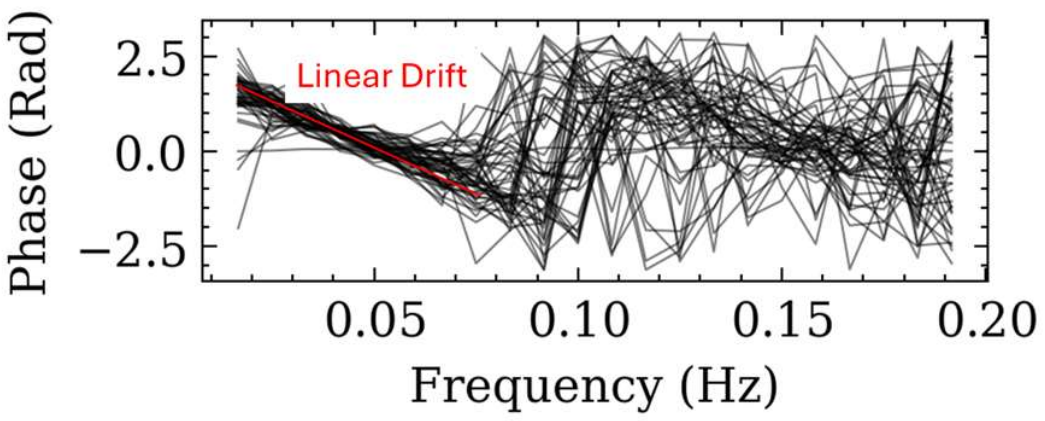

***Figure 18 - V (input)- Q(output) Phase Estimate***

Finally, such large time delays create harmonic components, even in the case of linear systems. Taking the simple case of a closed loop proportional controller with gain $K_p > 0$ with feedback delay $t_d$, connected to a plant with unit gain, the characteristic equation is,

$$\frac{1}{K_p} + e^{-st_d} = 0 \tag{9}$$

The system exhibits infinitely many solutions (oscillatory modes) at frequencies: $\{(2n + 1)/2t_d, n = 0,1, \ldots\}$. Thus, a time delay of 10 sec. results in modes at odd integer multiples of 0.05 Hz. The superposition of these damped modes produces a response morphologically similar to a damped square wave, explaining the observed behavior in small signal (linear) regime.

### 3.2.3 Post-Tuning Response

Initial operation revealed significant oscillatory behavior in the voltage control loops, necessitating a revision of the controller’s parameters. The tuning was performed by the PPC vendor, with the primary objective during the tuning phase was to ensure system stability. Given the fact that explicit performance requirements for the rise time and settling time were not defined, the strategy prioritized stability over speed. This can be observed in the open loop controller transfer function estimates (see ***Figure 19***), where the tuning significantly reduced the effective gain. Consequently, the plant’s response to the same outage (see ***Figure 20***), presents a slow and overdamped response. We highlight that the tuning approach used by the vendor is empirical, it prioritized stability margin over response speed, which is a common industry practice when high-fidelity models are unavailable.

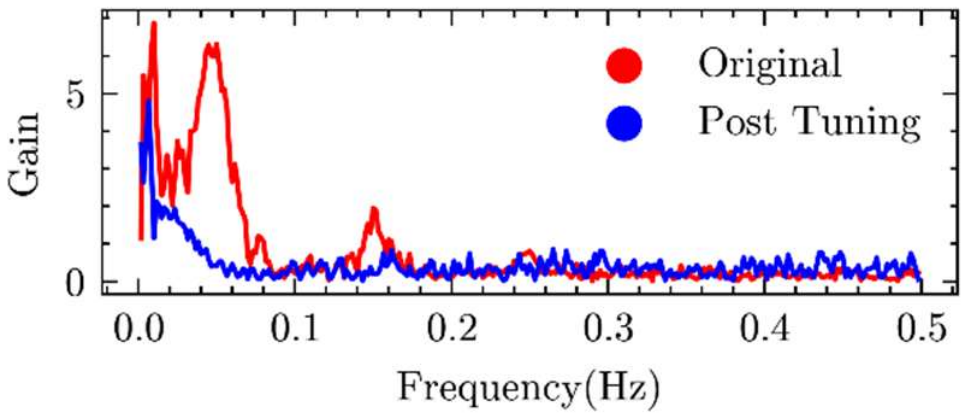

***Figure 19 - Q-V Transfer Function Estimate***

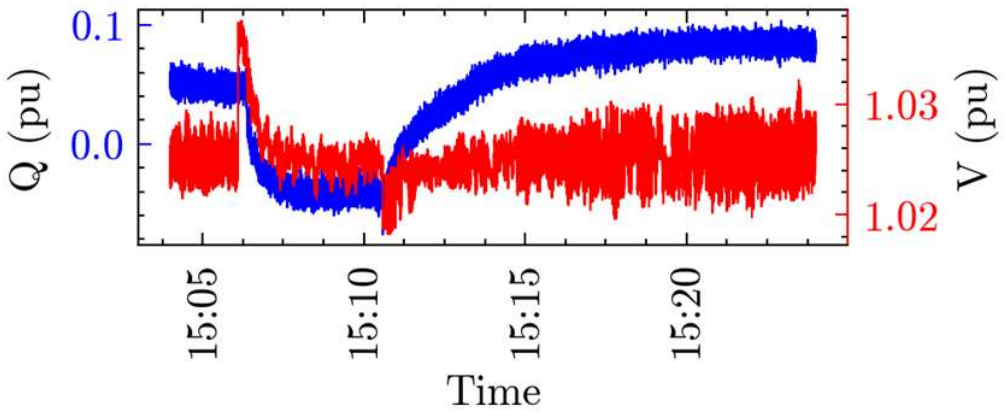

***Figure 20 - Post-Tuning Response to Same Outage***

## 3.3 Case 3: Dynamic Behavior Analysis of a PV Plant at Sunrise and Sunset

### 3.3.1 Plant Details and Event Description

This case considers a 105 MW utility-scale PV plant with 42 inverters connected to a 34.5 kV collection system feeding into a 115 kV transmission network. The system includes a 12.5 MVAR capacitor bank and a Power Plant Controller (PPC) that coordinates reactive power to regulate voltage and power factor at the point of interconnection (POI). The PPC enforces a 0.95 lagging to 0.95 leading power factor limit and ±5% voltage limits at the POI. On 4 May 2024 around 11:15 PM UTC, an oscillation detection tool [30] flagged a "perceived oscillation" in the 0.01–0.15 Hz band lasting approximately 40 minutes that violated a pre-defined threshold of Root Mean Squared (RMS) energy. ***Figure 21*** shows the aggregate current at the POI during this interval, which corresponded to very low active power due to low irradiance conditions.

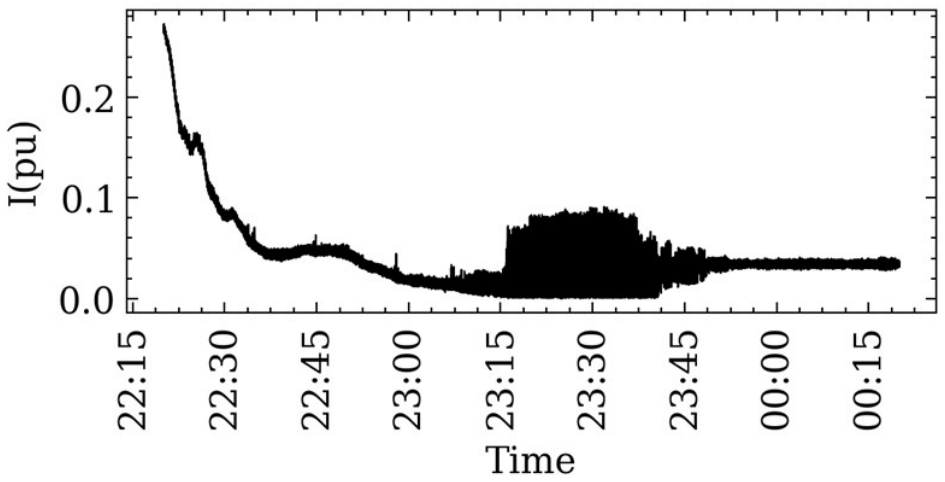

***Figure 21 - Current Magnitude (Time Domain)***

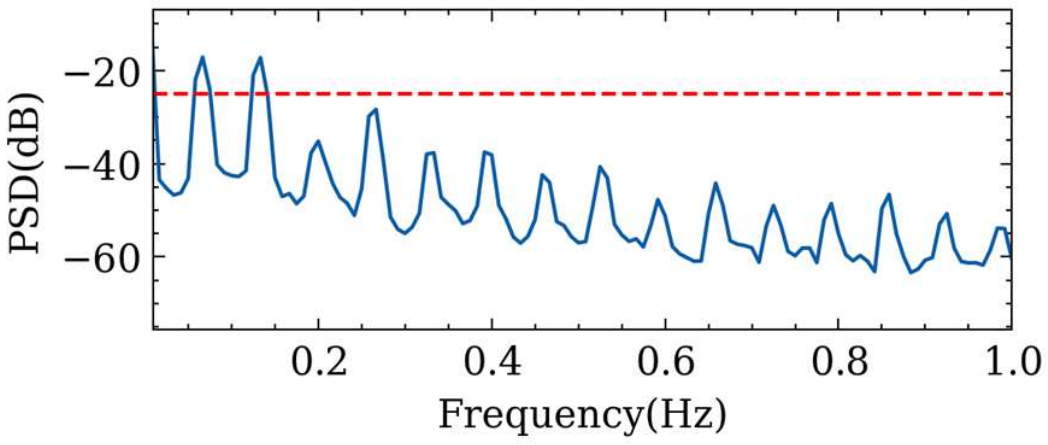

***Figure 22 - Current Magnitude Spectrum***

### 3.3.2 Spectral Characterization of Event

The estimated PSD from a 20-minute POI current magnitude segment (shown in ***Figure 22***) reveals dominant spectral peaks at 0.07 Hz, with corresponding harmonic peaks at higher frequencies, typical of nonlinear behavior. To characterize its temporal pattern, a five-day spectrogram of current magnitude (starting on 4 May 2024) was computed (see ***Figure 23***), showing narrow-band oscillations at similar low frequencies appear daily near sunrise and sunset during low-generation periods. It also confirms the fundamental 0.07 Hz component and harmonics recur consistently under near-zero active power conditions. This indicates the perceived oscillation is a recurring dynamic pattern rather than an isolated event, directly linked to low irradiance operation.

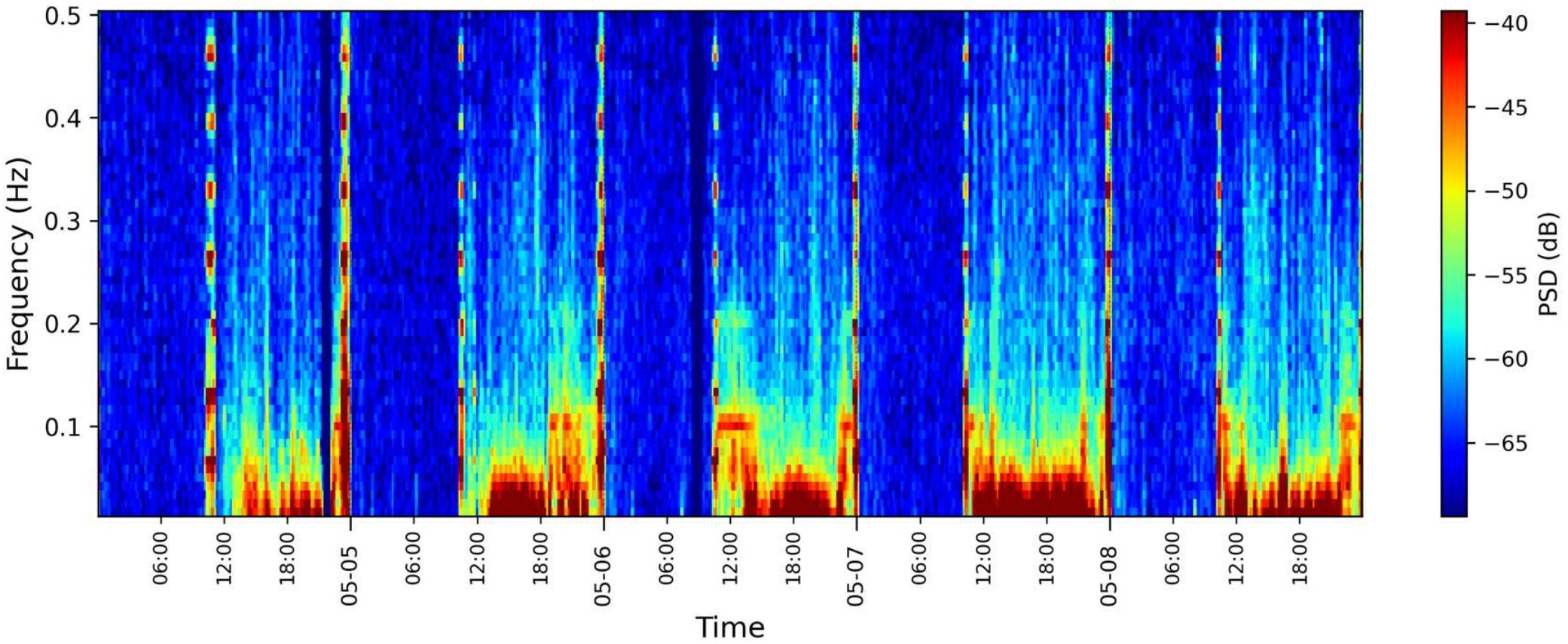

***Figure 23 – Solar Plant Current Magnitude Spectrogram Zoomed Into < 0.5 Hz***

### 3.3.3 Underlying Mechanism

The response is driven by interaction between PPC logic, inverter behavior, and power factor limits at POI. ***Figure 24*** shows that oscillations appear only in reactive power near 11:15 PM UTC when active power falls below ~1 MW (0.01 pu). At this threshold, the PPC disables POI voltage control and sends 0 MVAR setpoint to all inverters. Simultaneously, inverter documentation indicates that inverters transition from maximum power point tracking (MPPT) to stand-by mode when $V_{dc} < 860\,V$ $(P_{in} < 22kW)$, which is close to 1 MW total plant output. The manufacturer also notes that the reactive power and PF measurements accuracy degrades as such low dc power levels.

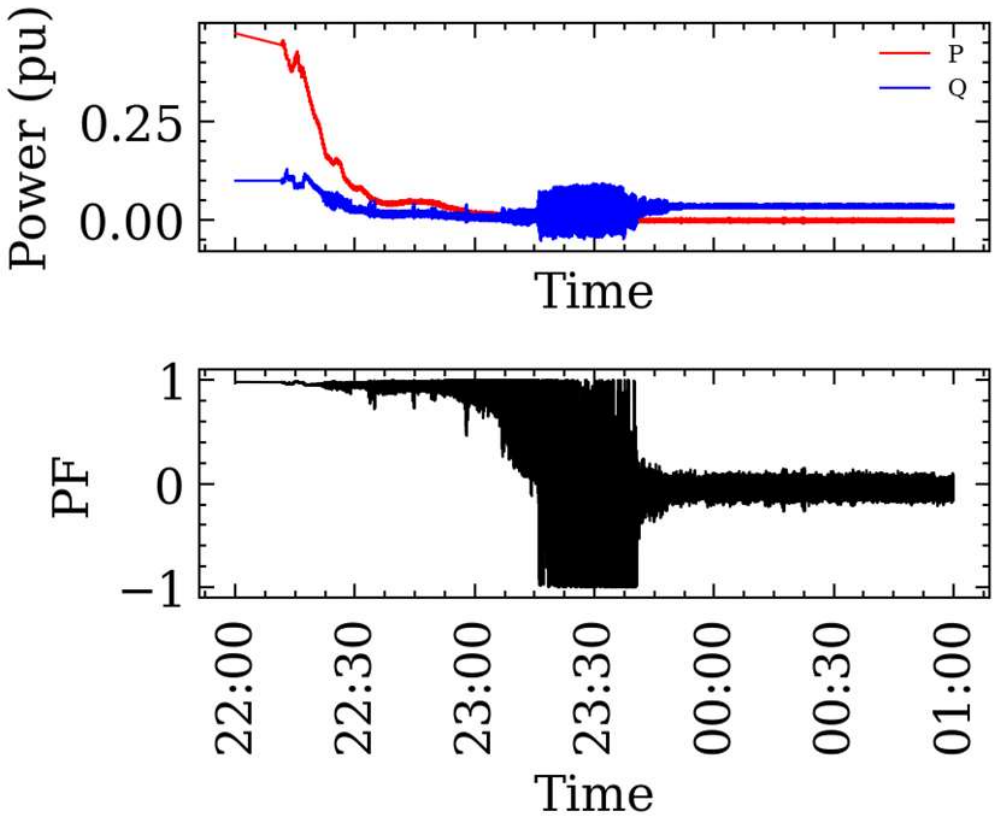

***Figure 24 - P, Q, and PF at solar plant output***

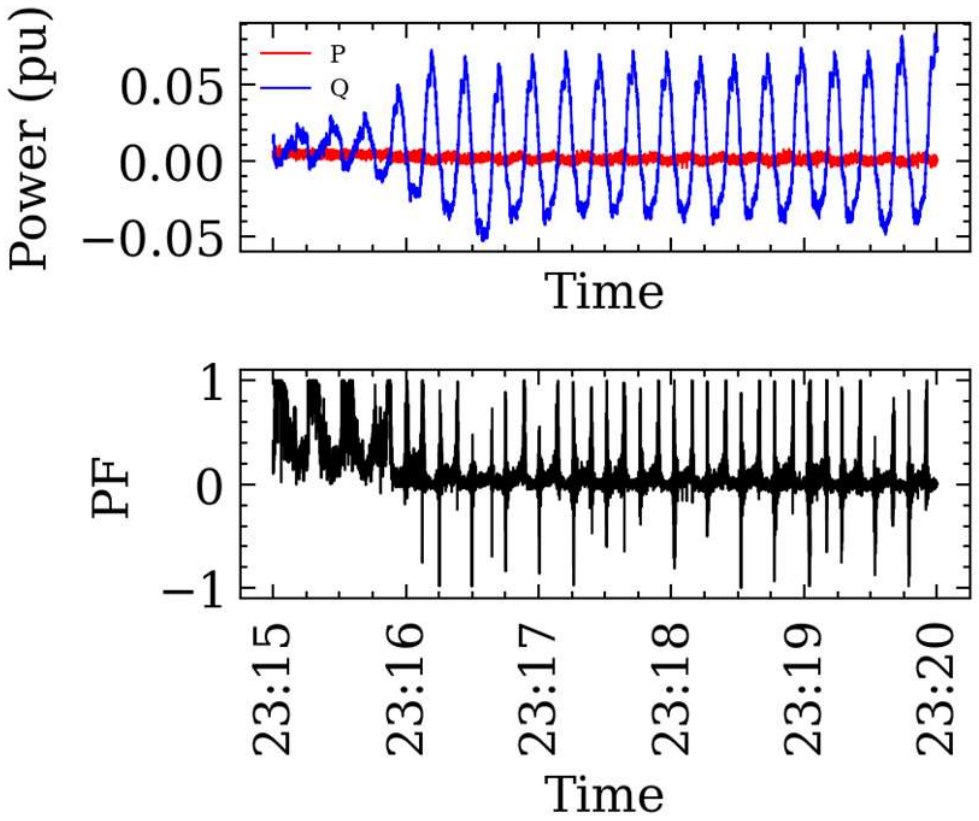

***Figure 25 - P, Q, PF at reactive power fluctuation onset***

Finally, ***Figure 25*** reveals the root cause: as active power varies near zero, the current direction reverses between injecting and absorbing power (for transformer energization). When positive, inverter control targets PF ≈ 0.95 to 1; when negative, the target switches to −0.95 to −1. This repeated PF target reversal, combined with disabled voltage control and measurement inaccuracy, generates nonlinear reactive power swings that manifests as low-frequency oscillations with harmonics, as seen earlier in PSD and spectrograms. Mitigation of these low-power dynamic interactions is presently under review by the utility, with definitive operational guidance forthcoming upon the resolution of the identified logic conflicts.

# 4 Conclusion

Measurement-based analytics are indispensable for identifying real-world IBR dynamics that simulation models often fail to capture or represent. By diagnosing hardware-induced limit cycles, 10-second control delays, and nonlinear logic, this work provides a reliable diagnostic path when traditional models are inaccurate, proprietary, or non-existent. This study synthesized three distinct interactions. (1) Preventive Diagnostics: Tracking a critical 10–11 Hz mode revealed that stability margins can degrade over months, providing quantifiable early-warning indicators. (2) Hidden Control Dynamics: 10-second feedback delays can produce non-sinusoidal responses even in small-signal regimes. (3) Operational Vulnerabilities: Logic analysis isolated power-factor target reversals during low-power periods below 1 MW. While simulation remains a core engineering tool, these data-driven insights provide the essential validation layer required to verify performance and manage grid stability in an increasingly complex, model-scarce environment.